%% file: main.tex
\pdfoutput=1
\documentclass[11pt,a4paper]{article}
\usepackage[utf8]{inputenc}
\usepackage[margin=2.6cm]{geometry}
\usepackage{amsmath,amssymb,amsthm}
\usepackage{graphicx,booktabs,xcolor}
\usepackage{caption,float}
\usepackage{cite}
\usepackage[protrusion=true,expansion=false]{microtype}
\usepackage[hyphens]{url}
\usepackage[colorlinks=true,linkcolor=blue!50!black,citecolor=blue!50!black,urlcolor=blue!50!black]{hyperref}
\hypersetup{pdftitle={Bootstrapping 2d unitary rational CFTs},pdfauthor={Ning Su}}
\numberwithin{equation}{section}

\newcommand{\arxiv}[1]{\href{https://arxiv.org/abs/#1}{arXiv:#1}}

\title{\textbf{Bootstrapping 2d unitary rational CFTs}}
\author{Ning Su\\[4pt]
\small Yau Mathematical Sciences Center, Tsinghua University, Beijing, China}
\date{}

\begin{document}
\maketitle

\begin{abstract}
\noindent
We study the reconstruction program for two-dimensional unitary rational conformal field theories. A key step is
to find all possible chiral partition functions for given modular matrices $S$, $T$ and central charge $c$. We
develop a numerical bootstrap method for this problem, including an integer scan algorithm that systematically
imposes the integrality condition on the coefficients of the partition functions. The method works even for modular data
of high rank. We apply it to modular data of rank 11 and 12 for which no realization was known. For the rank 11
modular data at $c=32/5$ we find exactly two partition functions, and we construct a chiral algebra that realizes
one of them, as a coset of $SU(3)_1\times(E_7)_1$.
\end{abstract}

\setcounter{tocdepth}{1}
\tableofcontents

\section{Introduction}

\subsection{The reconstruction program}

In a 2d unitary rational conformal field theory (RCFT), the holomorphic
fields and their operator product expansion (OPE) form the chiral algebra, which has finitely many irreducible representations. Almost all known chiral algebras can be constructed from a few building blocks, WZW models and lattice theories, by taking tensor products, extensions, orbifolds and cosets. Whether these constructions exhaust
all unitary RCFTs is an old question. Answering it requires a classification
that does not rely on the construction approach.

Given an RCFT one can read off, in turn,
\begin{itemize}
\item its chiral algebra;
\item the character of each representation. Together they form a vector
$Z=(Z_1,\ldots,Z_r)$, the chiral partition function, where $r$ is the rank;
\item the modular data: matrices $S$ and $T$ with ${Z(-1/\tau)=S\,Z(\tau)}$ and ${Z(\tau+1)=T\,Z(\tau)}$.
\end{itemize}
Information is lost at each step, from the theory to its chiral algebra, to the
partition function, and to $S$ and $T$. The reconstruction program~\cite{MMSrec,Hohn,TenerWang,Rayhaun} runs in the
opposite direction. It aims to
recover the theory layer by layer, based on consistency conditions.

\paragraph{Step 1: modular data.}
The matrices $S$ and $T$ must generate a representation of $SL(2,\mathbb Z)$, and
the fusion coefficients computed from the Verlinde formula must be non-negative
integers. At fixed rank there are finitely many such pairs up to
equivalence~\cite{BNRW}. Ng, Rowell and Wen have tabulated most of them up to rank 12~\cite{NRW}. Further
entries at ranks 8, 11 and 12 were found in~\cite{Atlas}, which also excludes some of the
earlier ones and extends the search numerically to rank 22.

\paragraph{Step 2: partition functions.}
For each set of modular data and each allowed $c$, find all $Z$ that transform
with the given $S$ and $T$ and whose expansion coefficients are non-negative
integers. This is the main subject of this paper.

\paragraph{Step 3: chiral algebras.}
For a given $Z$, find all chiral algebras whose characters are $Z$, or show that
none exists.

\paragraph{Step 4: the full CFT.}
The chiral partition function $Z$ is only modular covariant. Gluing the holomorphic
and anti-holomorphic halves gives the modular invariant torus partition function
\begin{equation}
\mathcal Z(\tau,\bar\tau)=\sum_{i,j}M_{ij}\,Z_i(\tau)\,\overline{Z_j(\tau)} ,
\end{equation}
where $M$ must have non-negative integer entries. Modular invariance demands
$[M,S]=[M,T]=0$, and uniqueness of the vacuum demands $M_{11}=1$. For $SU(2)_k$ the
solutions follow the A-D-E classification~\cite{CIZ}.

Each step may have several answers, or none. One set of modular data can have
several partition functions, one partition function can have several chiral
algebras, and one chiral algebra can have several $M$. For example, the rank 12
modular data of Haagerup type has two partition functions at $c=8$, with 6 and 19 currents
(fields of weight one), respectively~\cite{EG}. The first is realized by exactly two
inequivalent chiral algebras~\cite{Jiao,Riesen,HuangTC,Arhancet,DJX}. The second is not realized
by any chiral algebra~\cite{Arhancet}. A method is therefore needed that lists all answers;
finding one solution is not enough.

\begin{figure}[t]
\centering
\input{fig_program}
\caption{The four steps of the reconstruction program, and how far the first
three have been carried out.}
\label{fig:program}
\end{figure}
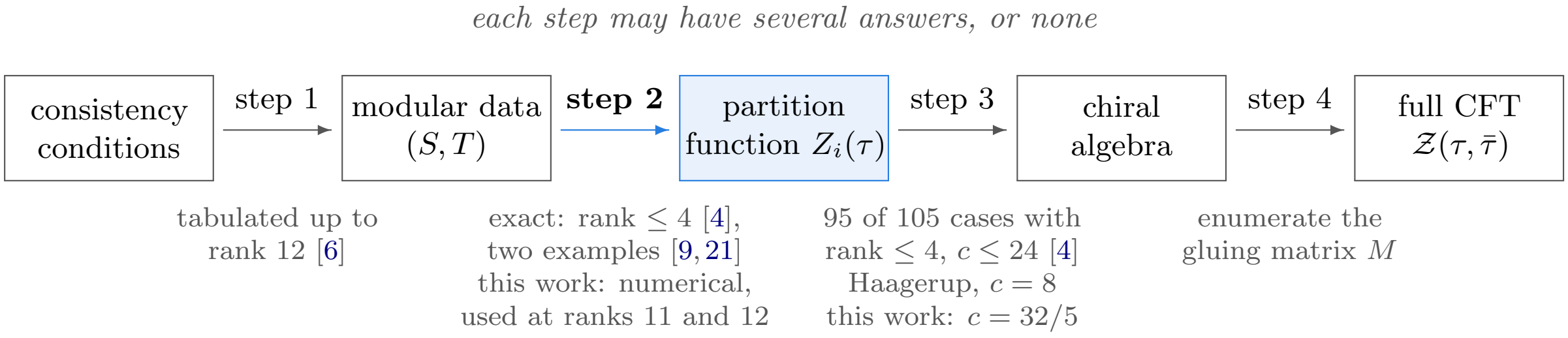

The current status is as follows (figure~\ref{fig:program}). Step 1 is largely complete up to rank 12. For
step 2 there are two approaches. One solves modular linear differential
equations, which give the characters together with $S$ and $T$~\cite{MMS,KLP,GS}.
So far it covers at most six characters, and only small values of the Wronskian
index. The other uses vector-valued modular forms~\cite{BG1,BG2,Gannon}. It needs
one explicit function that transforms with the given $S$ and $T$, for example the
characters of a known theory, and this function must be found case by case. This
has been done for rank $\le4$~\cite{Rayhaun}, and for two examples at rank
12~\cite{EG} and rank 22~\cite{GM}. Step 3 has been completed for most cases with
rank $\le4$ and $c\le24$~\cite{Rayhaun}, and for the Haagerup example above.

\subsection{This work}

We give a numerical method for step 2. Its only input is $S$, $T$ and $c$, and it
finds all possible partition functions.

To state the problem precisely, we expand $Z_i$ in Virasoro characters. For $c>1$
they are
\begin{equation}
\chi_h(\tau)=\frac{q^{\,h-c/24}}{\prod_{m\ge1}(1-q^m)},\qquad
\chi_{\rm vac}(\tau)=\frac{q^{-c/24}\,(1-q)}{\prod_{m\ge1}(1-q^m)},\qquad
q=e^{2\pi i\tau},
\end{equation}
where the factor $(1-q)$ in the vacuum character removes the null state
$L_{-1}\lvert0\rangle$. The matrix $T$ is diagonal and tells us which $h$ can
appear: under $\tau\to\tau+1$, $\chi_h$ picks up the phase $e^{2\pi i(h-c/24)}$,
which must be equal to $T_{ii}$. This fixes $h$ up to an integer. The possible
weights are therefore $s_i$, ${s_i+1}$, ${s_i+2}$, \ldots, with a known
$0\le s_i<1$, and
\begin{equation}
\label{eq:expansion}
Z_i(\tau)=\sum_{n=0}^{\infty} d^{(i)}_n\,\chi_{s_i+n}(\tau),\qquad i=1,\ldots,r .
\end{equation}
The vacuum representation is $i=1$, with $s_1=0$ and $d^{(1)}_0=1$; its first term
is $\chi_{\rm vac}$. The vacuum is unique, so $d^{(i)}_0=0$ in any other
representation with $s_i=0$. The only unknowns are the numbers $d^{(i)}_n$ of Virasoro
primaries at each weight, which are non-negative integers. What remains is the
$S$ condition, which we call the crossing equation,
\begin{equation}
\label{eq:crossing}
Z_i(-1/\tau)=\sum_j S_{ij}\,Z_j(\tau).
\end{equation}
The question is therefore:
\begin{quote}
\emph{Given $S$, $T$ and $c$, find all non-negative integers $d^{(i)}_n$ that
solve the crossing equation.}
\end{quote}
Our method is an efficient brute-force search that exhausts all integer
solutions.

Our main example is the rank 11 modular data at $c=32/5$ in the tables
of~\cite{NRW}, for which no partition function or chiral algebra was known. We
find exactly two solutions, with 13 and 28 currents, and construct a chiral
algebra that realizes the second.

Section~\ref{sec:method} presents the method and the results. Section~\ref{sec:voa} gives the
chiral algebra at $c=32/5$, and section~\ref{sec:discussion} is a discussion.

\section{Method and results}
\label{sec:method}

\subsection{Holomorphic modular bootstrap for given modular data}
\label{sec:review}

The numerical modular bootstrap~\cite{Hellerman,FK,CLY} uses linear functionals to derive
bounds from the modular invariance of a single partition function $Z(\tau,\bar\tau)$, or from
the modular transformation of a vector of partition functions~\cite{LS1,LS2}. The bounds can be
improved by using that the degeneracies are integers~\cite{FL,Chiang,BLLT}. Here we use a
similar approach for holomorphic partition functions $Z_i(\tau)$ with given modular data.
Below we derive the equations in detail, and show how to bound one coefficient $d^{(i)}_n$
from above and below.

The function $(-i\tau)^{1/4}\eta(\tau)$ is invariant under $\tau\to-1/\tau$, because
the Dedekind function satisfies $\eta(-1/\tau)=\sqrt{-i\tau}\,\eta(\tau)$. We multiply both
sides of the crossing equation \eqref{eq:crossing} by this factor and write
$\hat Z_i=(-i\tau)^{1/4}\eta\,Z_i$. The equation keeps its form,
\begin{equation}
\label{eq:hat}
\hat Z_i(-1/\tau)=\sum_j S_{ij}\,\hat Z_j(\tau),
\end{equation}
and the infinite product in the characters cancels,
\begin{equation}
\label{eq:chihat}
\hat\chi_h(\tau)=(-i\tau)^{1/4}\,e^{2\pi i\tau\left(h-\frac{c-1}{24}\right)},\qquad
\hat\chi_{\rm vac}=\hat\chi_0-\hat\chi_1 .
\end{equation}

The equations \eqref{eq:hat} are not all linearly independent. To find the independent ones, let
$\omega$ be a left eigenvector of $S$, $\sum_i\omega_iS_{ij}=\lambda\,\omega_j$, and let
$f=\sum_i\omega_i\hat Z_i$. Then \eqref{eq:hat} gives $f(-1/\tau)=\lambda f(\tau)$. The
even and odd parts $f^\pm(\tau)=f(\tau)\pm f(-1/\tau)$ satisfy
$f^\pm(-1/\tau)=\pm f^\pm(\tau)$ by definition, and $f^\pm(-1/\tau)=\lambda f^\pm(\tau)$ by
this equation, so
\begin{equation}
(\lambda\mp1)\,f^\pm(\tau)=0 .
\end{equation}
Since $S^4=1$, there are three cases:
\begin{itemize}
\item $\lambda=1$: the odd part vanishes, $f^-=0$.
\item $\lambda=-1$: the even part vanishes, $f^+=0$.
\item $\lambda=\pm i$: both parts vanish, so $f=0$.
\end{itemize}
The equations of the last case say that charge conjugate representations have equal
partition functions. For example, in $SU(3)_1$ the second and third representations are
conjugate, the eigenvector with $\lambda=i$ is $\omega\propto(0,-1,1)$, and $f=0$ says that
$Z_2=Z_3$. We solve these equations by using the same coefficients for two conjugate
representations.

Let $\omega^{(a)}$, $a=1,2,\ldots\,$, be a real basis of the eigenvectors with
$\lambda=\pm1$, and let $\lambda_a$ be their eigenvalues. The remaining equations are, one
for each $a$,
\begin{equation}
\label{eq:indep}
\sum_i\omega^{(a)}_i\,\bigl[\hat Z_i(\tau)-\lambda_a\,\hat Z_i(-1/\tau)\bigr]=0 .
\end{equation}

We insert the expansion \eqref{eq:expansion} into \eqref{eq:indep} and get, for each $a$, the sum
rule
\begin{equation}
\label{eq:sumrule}
\hat F^{(a)}_{\rm vac}(\tau)+\sum_{(i,n)\neq(1,0)}d^{(i)}_n\,\hat F^{(a)}_{i,n}(\tau)=0 ,
\end{equation}
where
\begin{equation}
\label{eq:F}
\hat F^{(a)}_{i,n}(\tau)=\omega^{(a)}_i\,\bigl[\hat\chi_{s_i+n}(\tau)
-\lambda_a\,\hat\chi_{s_i+n}(-1/\tau)\bigr] ,
\end{equation}
and $\hat F^{(a)}_{\rm vac}$ is the same expression with $i=1$ and $\hat\chi_{\rm vac}$. For
a charge conjugate pair, the two terms are combined into one. Below we write
$\hat F_{i,n}$ and $\hat F_{\rm vac}$ for the vectors with components $a$.

We can now bound a single coefficient. The component $\hat F^{(a)}$ is odd under $\tau\to-1/\tau$ for $\lambda_a=1$ and even for
$\lambda_a=-1$. At the fixed point $\tau=i$, its derivatives $(\tau\partial_\tau)^m$ are
therefore non-zero only for odd $m$ if $\lambda_a=1$, and only for even $m$ if
$\lambda_a=-1$. We take a linear functional built from these derivatives,
\begin{equation}
\label{eq:alpha}
\alpha(\hat F)=\sum_a\sum_{m\le\Lambda}\alpha_{a,m}\,
(\tau\partial_\tau)^m\hat F^{(a)}(\tau)\Big|_{\tau=i},\qquad
m\ \text{odd for}\ \lambda_a=1,\quad m\ \text{even for}\ \lambda_a=-1,
\end{equation}
with real numbers $\alpha_{a,m}$. The derivatives are given in
appendix~\ref{app:functional}. To bound $d^{(1)}_1$, for example, we require
\begin{equation}
\alpha(\hat F_{1,1})=1,\qquad \alpha(\hat F_{i,n})\ge0\quad\text{for all}\
(i,n)\neq(1,0),(1,1).
\end{equation}
Acting with $\alpha$ on \eqref{eq:sumrule} and using $d^{(i)}_n\ge0$, we get the
upper bound
\begin{equation}
d^{(1)}_1=-\alpha(\hat F_{\rm vac})-\sum_{(i,n)\neq(1,0),(1,1)}d^{(i)}_n\,
\alpha(\hat F_{i,n})\ \le\ -\alpha(\hat F_{\rm vac}) .
\end{equation}
With $\alpha(\hat F_{1,1})=-1$ instead, the same argument gives the lower bound
$d^{(1)}_1\ge\alpha(\hat F_{\rm vac})$. Every such $\alpha$ gives a valid bound, and
we look for the one that gives the best bound. In the usual applications the
conformal weights are not known, and $\alpha$ must be non-negative on a continuous
range of $h$. Here $T$ fixes the weights, so the conditions are needed only at the
discrete values $h=s_i+n$, and finding the best $\alpha$ is a linear program.

Suppose we already know that $d^{(1)}_1=k$. Then its term in \eqref{eq:sumrule}
contains no unknown, and we can add it to the vacuum term,
\begin{equation}
\hat F_{\rm vac}\ \to\ \hat F_{\rm vac}+k\,\hat F_{1,1} .
\end{equation}
The sum rule has the same form as before with one fewer unknown, and we can bound the
next coefficient in the same way.

\subsection{Dual approach: integer scan}
\label{sec:scan}

The bounds above use only that the coefficients are non-negative. We now also impose that
they are integers. We choose a list of coefficients to scan, in any order and from any
of the representations, which we also call channels. We compute the lower and upper bounds of
the first coefficient. For each integer in this window we fix the coefficient to that value
and bound the next one, and so on. A branch whose window contains no integer is excluded. In
this way the scan enumerates all possibilities for the chosen coefficients. A similar iterative algorithm for
the case where the conformal weights are not known is used in~\cite{Zheng}.

It is not obvious that such a scan is feasible, because the number of branches could grow at
every level. The surprising observation is that after a few levels the integrality condition
rules out almost all branches: once a few coefficients are fixed, the window of the next one
is so narrow that it usually contains no integer.

As an example, we take the modular data labelled $11^{35,581}_{32/5,\,1964.}$ in~\cite{NRW}, with
rank 11 and $c=32/5$. The eleven $s_i$ are
\begin{equation}
0,\ \tfrac{2}{35},\ \tfrac{22}{35},\ \tfrac{32}{35},\ \tfrac15,\ 0,\ \tfrac37,\
\tfrac57,\ \tfrac67,\ \tfrac35,\ \tfrac15 .
\end{equation}
Channel 6 also has $s_6=0$, so the uniqueness of the vacuum requires $d^{(6)}_0=0$. We do not
impose this condition in the scan; the solutions that we find satisfy it automatically. We
scan the coefficients of the vacuum channel, $d_n\equiv d^{(1)}_n$, in the order
$n=1,2,\ldots\,$. Here $d_1$ is the number of currents.

\begin{table}[t]
\centering
\begin{tabular}{lll}
\toprule
fixed $(d_1,d_2,\ldots)$ & window of the next coefficient & integers in the window \\
\midrule
-- & $12.9999999\le d_1\le 56.7546760$ & $13,\ldots,56$ \\
\midrule
$(13)$ & $36.9999999\le d_2\le 37.0000001$ & $37$ \\
$(13,37)$ & $221.9999999\le d_3\le 222.0000001$ & $222$ \\
$(13,37,222)$ & $878.9999998\le d_4\le 879.0000001$ & $879$, solution A \\
\midrule
$(14)$ & $43.2666666\le d_2\le 49.5277778$ & $44,\ldots,49$ \\
$(14,44)$ & $257.2040814\le d_3\le 257.2040817$ & none \\
$(14,45)$ & $263.7551018\le d_3\le 263.7551021$ & none \\
\quad$\vdots$ & \quad$\vdots$ & \quad$\vdots$ \\
$(14,49)$ & $289.9591834\le d_3\le 289.9591838$ & none \\
\midrule
\quad$\vdots$ & \quad$\vdots$ & \quad$\vdots$ \\
\midrule
$(28)$ & $130.9999999\le d_2\le 224.9166667$ & $131,\ldots,224$ \\
$(28,131)$ & $677.9999999\le d_3\le 678.0000001$ & $678$ \\
$(28,131,678)$ & $2457.9999998\le d_4\le 2458.0000003$ & $2458$, solution B \\
\quad$\vdots$ & \quad$\vdots$ & \quad$\vdots$ \\
$(28,180)$ & $998.9999998\le d_3\le 999.0000002$ & $999$ \\
$(28,180,999)$ & $4170.4782570\le d_4\le 4170.4782612$ & none \\
\quad$\vdots$ & \quad$\vdots$ & \quad$\vdots$ \\
\bottomrule
\end{tabular}
\caption{Part of the integer scan at $c=32/5$.}
\label{tab:scan}
\end{table}

Table~\ref{tab:scan} shows part of the scan. We treat all values of $d_1$ in the same way. Only
two branches survive, with $(d_1,d_2)=(13,37)$ and $(28,131)$. In section~\ref{sec:direct} we
will see that they are two solutions of the crossing equation, which we call A and B.

We also observed empirically that once $d_1$ and $d_2$ are fixed, the lower and upper bounds on
$d_3$ coincide within the numerical precision, at a value that is linear in $d_1$ and $d_2$,
\begin{equation}
\label{eq:d3}
d_3=\frac{5787-522\,d_1+321\,d_2}{49} .
\end{equation}
The whole scan consists of 5712 linear programs, with derivatives up to order $\Lambda=20$ and
positivity imposed for $n\le60$. We set them up with simpleboot~\cite{simpleboot} and solve them with
SDPB~\cite{SDPB1,SDPB2}, with the parameters given in appendix~\ref{app:numerics}.\footnote{Because of such
linear relations between the coefficients, in practice we hot-start each linear program from the
previous one. It then typically takes about half a minute.}

\subsection{Primal approach}
\label{sec:direct}

The dual approach excludes values of the coefficients. The primal approach constructs the
solutions approximately. The crossing equation is linear in the coefficients, so we first solve it
numerically and then impose positivity and integrality. We use the same example.

We keep the terms with $n\le26$ in \eqref{eq:expansion}, which leaves $11\times27=297$ unknown
coefficients, and impose \eqref{eq:hat} at 46 points on the line $\tau=u+i$. The real and imaginary
parts give 1012 real linear equations, which we write as $Md=0$.\footnote{The values of $u$ are
equally spaced in $[-0.62,\,0.62]$, and we use 220 decimal digits. The parameters of the other computations
are given in appendix~\ref{app:numerics}.} The columns
of $M$ with large $n$ are exponentially small, so we first divide each column by its entry of largest
absolute value and rescale $d$ accordingly. Because of the truncation, a solution of the crossing
equation satisfies them only up to a very small error. We therefore look for the vectors $d$ for
which $|Md|$ is very small compared with $|d|$. Since
\begin{equation}
|Md|^2=d^{\mathsf T}\bigl(M^{\mathsf T}M\bigr)\,d ,
\end{equation}
they are the combinations of the eigenvectors of the $297\times297$ symmetric matrix
$M^{\mathsf T}M$ with very small eigenvalues. The square roots of the eigenvalues, that is, the
singular values of $M$, are in increasing order
\begin{equation}
\underbrace{10^{-52.4},\ 10^{-50.7},\ 10^{-50.5}}_{\text{solution space}},\qquad
10^{-11.6},\ \ldots
\end{equation}
The large gap shows that the solution space is three-dimensional.\footnote{That the dimension is
finite is a known theorem on vector-valued modular forms~\cite{BG1}. A lower bound on the dimension
can be computed from $S$, $T$ and $c$~\cite{Gannon}. Here it is also 3.} One dimension is the overall
normalization, which is fixed by $d^{(1)}_0=1$, so there are two free parameters. This is why $d_1$
and $d_2$ determine $d_3$ in \eqref{eq:d3}.

\begin{figure}[t]
\centering
\includegraphics[width=0.72\textwidth]{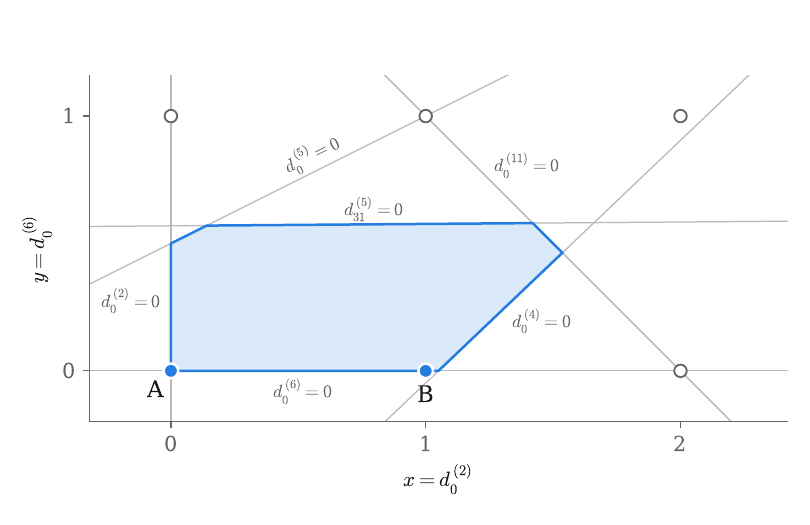}
\caption{The region allowed by positivity at $c=32/5$ (shaded). Each edge is
labelled by the coefficient that vanishes there. Filled dots are the two
solutions, open dots are excluded lattice points.}
\label{fig:polygon}
\end{figure}

We choose $x=d^{(2)}_0$ and $y=d^{(6)}_0$ as the two free parameters. Every other $d^{(i)}_n$ is then
linear in $x$ and $y$, $d^{(i)}_n=a^{(i)}_n+b^{(i)}_n\,x+c^{(i)}_n\,y$. We find that $a^{(i)}_n$,
$b^{(i)}_n$ and $c^{(i)}_n$ are all integers,\footnote{Numerically they are
integers to within $10^{-18}$, and we round them. We repeated the computation with $n\le40$ and
$n\le50$. The two results agree for $n\le31$, and we use the coefficients in this range.} for example
\begin{equation}
\label{eq:linear}
d^{(1)}_1=13+15x+36y,\qquad d^{(1)}_2=37+94x+451y,\qquad
d^{(1)}_3=222+456x+2571y .
\end{equation}

It remains to impose positivity and integrality. Each condition $d^{(i)}_n\ge0$ is a half-plane in
the $(x,y)$ plane, and together they give the small polygon in figure~\ref{fig:polygon}. The
non-negative integer solutions are the lattice points in this polygon. There are only two, $(0,0)$
and $(1,0)$, with $d_1=13$ and $28$. They are the solutions A and B of table~\ref{tab:scan}. Their
vacuum characters are
\begin{equation}
\label{eq:vacAB}
\begin{aligned}
Z_1^{\rm A}&=q^{-4/15}\,(1+13q+51q^2+286q^3+\cdots),\\
Z_1^{\rm B}&=q^{-4/15}\,(1+28q+160q^2+866q^3+\cdots),
\end{aligned}
\end{equation}
and the leading coefficients of all channels are given in table~\ref{tab:AB}. More coefficients are
listed in appendix~\ref{app:data}.

\begin{table}[!ht]
\centering
\renewcommand{\arraystretch}{1.25}
\begin{tabular}{l*{11}{c}}
\toprule
$i$ & 1 & 2 & 3 & 4 & 5 & 6 & 7 & 8 & 9 & 10 & 11 \\
\midrule
$s_i$ & $0$ & $\tfrac2{35}$ & $\tfrac{22}{35}$ & $\tfrac{32}{35}$ & $\tfrac15$ &
$0$ & $\tfrac37$ & $\tfrac57$ & $\tfrac67$ & $\tfrac35$ & $\tfrac15$ \\
$d^{(i)}_0$, solution A & 1 & 0 & 7 & 21 & 1 & 0 & 7 & 21 & 35 & 25 & 2 \\
$d^{(i)}_0$, solution B & 1 & 1 & 26 & 1 & 2 & 0 & 1 & 27 & 26 & 25 & 1 \\
\bottomrule
\end{tabular}
\caption{The leading coefficients of the two solutions at $c=32/5$.}
\label{tab:AB}
\end{table}

The whole computation takes about two minutes. Gannon and Morrison enumerated solutions in the same
way for an example at rank 22~\cite{GM}, with a solution space obtained by exact methods.

\subsection{Combining the two approaches}
\label{sec:compare}

The two approaches are complementary. The primal approach gives approximate solutions and shows
which coefficients to scan. The dual approach can then exclude all other values
of these coefficients.

In section~\ref{sec:scan} we scanned $d_1$ and $d_2$. For most integers $d_1$ and $d_2$,
the $d_3$ given by \eqref{eq:d3} is not an integer, and the scan has to exclude these cases one by one. If we scan
$y=d^{(6)}_0$ and $x=d^{(2)}_0$ instead, integer values of $x$ and $y$ give integers for all other
coefficients. Both are non-negative, so only upper bounds are needed:
\begin{equation}
\label{eq:xybounds}
d^{(6)}_0\le0.9803\ \ \Rightarrow\ \ d^{(6)}_0=0,\qquad\quad
d^{(2)}_0\big|_{d^{(6)}_0=0}\le1.1174\ \ \Rightarrow\ \ d^{(2)}_0=0\ \text{or}\ 1 .
\end{equation}
These two bounds replace the 5712 linear programs of section~\ref{sec:scan}.

Such bounds can be made rigorous, as in the bootstrap of hyperbolic
surfaces~\cite{KMP,GPSX}. We stop the solver at a small but finite duality gap, so that all
inequalities hold with a margin. The margin must also cover arbitrarily large $n$, so we
include the condition for $n\to\infty$ in the linear program. Then we round the functional to
rational numbers and check the inequalities rigorously. By appendix~\ref{app:functional},
$\alpha(\hat F_{i,n})$ is a positive exponential times a polynomial in the conformal weight,
so its sign can be checked for all $n$ at once. For the two bounds in
\eqref{eq:xybounds}, derivatives up to order $\Lambda=3$ are sufficient, and each functional
consists of 22 rational numbers with six decimal digits. Both functionals are included in the data
release.

This proves that every non-negative integer solution at $c=32/5$ has $d^{(6)}_0=0$ and
$d^{(2)}_0=0$ or $1$. In each of the two cases the other coefficients can be bounded one by one in the
same way. For $d_1$ and $d_2$ we find that the bounds leave a single integer, $(d_1,d_2)=(13,37)$ and
$(28,131)$, in agreement with solutions A and B.

\subsection{Results for other modular data}
\label{sec:results}

In this section we count only the solutions with a unique vacuum. At $c=32/5$ this condition was
satisfied automatically, but in general it is not: for example, three of the nine non-negative integer
solutions for $11^{48,634}_{3,\,1337.}$ at $c=11$ have a second vacuum.

We first tested the primal approach on examples with known exact answers. For the rank 4 modular data
of $(G_2)_2$ we find one solution at $c=14/3$ and eleven at $c=38/3$, and for the rank 12 modular data
of Haagerup type we find two solutions at $c=8$. The coefficients agree one by one with the exact
results of~\cite{Rayhaun} and~\cite{EG}.

We then applied it to the five sets of modular data that Table VIII of~\cite{NRW} lists without a
known realization,\footnote{Two of them, $12^{39,406}_{4,\,1276.}$ and $12^{21,464}_{0,\,3926.}$,
violate a bound on the higher Frobenius--Schur indicators~\cite{NS} that was not imposed
in~\cite{NRW}, and are therefore excluded at step~1, see~\cite{Atlas}.} each at the smallest allowed
$c>1$. The first has no solution at $c=3$, so we also treated it at $c=11$. The results are given in
table~\ref{tab:results}. In all cases the dimension of the solution space equals the lower bound
of~\cite{Gannon}. We also studied the twisted Haagerup modular data $12^{117,251}_{0,\,1276.}$ at
$c=8$, for which the solution space was given in~\cite{EG}. We find four solutions, with 3, 16, 30 and
43 currents. The coefficients of all solutions are included in the data release
(appendix~\ref{app:data}).

\suppressfloats[t]
\begin{table}[!ht]
\centering
\small\renewcommand{\arraystretch}{1.25}
\begin{tabular}{lcccl}
\toprule
label in~\cite{NRW} & $c$ & dimension & solutions & currents \\
\midrule
$11^{48,634}_{3,\,1337.}$ & $3$ & 2 & 0 & -- \\
$11^{48,634}_{3,\,1337.}$ & $11$ & 5 & 6 & 13, 45, 47, 77, 79, 111 \\
$11^{35,581}_{32/5,\,1964.}$ & $32/5$ & 3 & 2 & 13, 28 \\
$12^{39,406}_{4,\,1276.}$ & $4$ & 2 & 1 & 3 \\
$12^{21,464}_{0,\,3926.}$ & $8$ & 5 & 2 & 13, 20 \\
$12^{63,774}_{0,\,3926.}$ & $8$ & 5 & 4 & 10, 17, 37, 44 \\
\bottomrule
\end{tabular}
\caption{Results for the modular data listed without a known realization in~\cite{NRW}: the dimension
of the solution space, the number of solutions with a unique vacuum, and the number of currents of
each of them.}
\label{tab:results}
\end{table}

$S$ and $s_i$ determine $c$ only modulo 8. As $c$ increases, the dimension of the solution space and
the number of solutions grow, and for sufficiently large $c$ there can be infinitely many.

\section{A chiral algebra at \texorpdfstring{$c=32/5$}{c=32/5}}
\label{sec:voa}

Solution B of section~\ref{sec:direct} has eleven channels. In this section we present a
chiral algebra $K$ whose eleven irreducible representations have precisely
these characters.\footnote{A unitary modular tensor category with the complex conjugate of this
modular data was recently constructed in~\cite{Atlas}. This does not give a partition function or a
chiral algebra.}

\subsection{Construction}
\label{sec:construction}

We start from the chiral algebra $V=SU(3)_1\times(E_7)_1$, which has central
charge 9. The algebra $K$ is a coset of $V$ by a Virasoro algebra with $c=\tfrac{13}5$.

Recall that $(E_7)_1$ contains $SU(2)_1^3\times SO(8)_1$. Let $J^a$ denote the 17
currents of $SU(3)_1\times SU(2)_1^3$, and define
\begin{equation}
\label{eq:TC}
T_C=\sum_{a,b}c_{ab}:\!J^aJ^b\!: ,
\end{equation}
with the coefficients $c_{ab}$ given in appendix~\ref{app:TC}. Using the $JJ$
OPE and the relations that hold at level one, such as $:\!J^+J^+\!:\,=0$ in
$SU(2)_1$, one finds
\begin{equation}
\label{eq:TCTC}
T_C(z)T_C(w)\sim\frac{6/5}{(z-w)^4}+\frac{2T_C(w)}{(z-w)^2}
+\frac{\partial T_C(w)}{z-w} .
\end{equation}
Thus $T_C$ generates a Virasoro algebra with $c=\tfrac{12}5$, and
$T_K=T_C+T_{SO(8)}$, where $T_{SO(8)}$ is the stress tensor of $SO(8)_1$, has central
charge $\tfrac{12}5+4=\tfrac{32}5$. The remaining part of the stress tensor $T_V$ of
$V$, that is, $T_R=T_V-T_K$, generates a Virasoro algebra with
$c=\tfrac{13}5$ and commutes with $T_K$,
\begin{equation}
\label{eq:TKTR}
T_K(z)T_R(w)\sim0 .
\end{equation}
The operators of $V$ can therefore be chosen to have definite weights $(h_K,h_R)$ with respect to $T_K$ and
$T_R$, with $h=h_K+h_R$.

The chiral algebra $K$ consists of all operators in $V$ that have no singular OPE
with $T_R$,
\begin{equation}
\label{eq:K}
K=\{\,A\in V:\ T_R(z)A(w)\sim0\,\} .
\end{equation}
These are exactly the operators with $h_R=0$. They close under the OPE. Their stress tensor is $T_K$, so $K$ has
central charge $\tfrac{32}5$. In the language of vertex operator algebras, $K$ is
the commutant in $V$ of the Virasoro algebra generated by $T_R$,
\begin{equation}
\label{eq:coset}
K=\mathrm{Com}_V\bigl(\mathrm{Vir}(T_R)\bigr)
=\frac{SU(3)_1\times(E_7)_1}{\mathrm{Vir}_{c=13/5}} .
\end{equation}
This is the usual coset construction $G/H$~\cite{GKO}, except that $T_R$ is not the
Sugawara stress tensor of a subgroup.

\paragraph{Sanity checks.} We compare $K$ with solution B. Among the $8+133=141$ currents of $V$, those with $h_R=0$ are exactly the 28 currents of
$SO(8)_1$. Among the operators of weight two, 160 have $h_R=0$. This agrees with
the vacuum character \eqref{eq:vacAB} of solution B.

The other 113 currents have $h_R\neq0$ and do not belong to $K$. The operators of
$K$ can act on them, however, so they are states in non-vacuum representations
of $K$, with weight $h_K=1-h_R$. From the coefficients of $T_C$ we find that
$h_K$ takes eight values,
\begin{equation}
\tfrac2{35},\ \tfrac15,\ \tfrac37,\ \tfrac35,\ \tfrac{22}{35},\ \tfrac57,\
\tfrac67,\ \tfrac{32}{35} ,
\end{equation}
which are precisely the conformal weights with $0<h<1$ in solution B. There are 26
currents with $h_K=\tfrac{22}{35}$, and 26 is also the leading coefficient of this
channel in solution B (table~\ref{tab:AB}). For $h_K=\tfrac35,\tfrac57,\tfrac67$ there are 25, 27 and 26 currents,
again equal to the leading coefficients of the corresponding channels.

\subsection{Result}

The chiral algebra $K$ has the following properties. It is simple, unitary and rational, and its
currents generate $SO(8)_1$. It has exactly eleven irreducible representations, whose
lowest weights and dimensions of the lowest-weight spaces are
\begin{center}
\upshape\renewcommand{\arraystretch}{1.25}
\begin{tabular}{l*{11}{c}}
\toprule
$i$ & 1 & 2 & 3 & 4 & 5 & 6 & 7 & 8 & 9 & 10 & 11 \\
\midrule
$h_i$ & $0$ & $\tfrac2{35}$ & $\tfrac{22}{35}$ & $\tfrac{32}{35}$ & $\tfrac15$ &
$1$ & $\tfrac37$ & $\tfrac57$ & $\tfrac67$ & $\tfrac35$ & $\tfrac15$ \\
dimension & 1 & 1 & 26 & 1 & 2 & 51 & 1 & 27 & 26 & 25 & 1 \\
\bottomrule
\end{tabular}
\end{center}
The coefficients of its characters agree with those of solution B for $n\le11$. The
matrices $S$ and $T$ and the fusion coefficients are those of the modular data
$11^{35,581}_{32/5,\,1964.}$ of~\cite{NRW}.

Moreover, $K$ is unique in the following sense: a unitary chiral algebra with $c=32/5$ that has the same number
of operators as $K$ at each weight $n\le8$ is isomorphic to $K$.

These statements have a complete formal proof in Lean~4, without additional assumptions, based on the library
of~\cite{LeanVOA}. It is available at \url{https://github.com/suning-git/bootstrapping-2d-rcft}. The proof was
developed with AI models. The author learned some Lean to read the definitions and the statements; the steps of
the proof were checked only by Lean. We believe that this is strong evidence that $K$ realizes solution B and is
unique in the above sense.

The agreement for $n\le11$ implies that the characters are equal to all orders: the eleven functions satisfy a
modular linear differential equation~\cite{MMS,KLP} of order 11 with Wronskian index 39, and its coefficients are
already fixed by the terms with $n\le8$.

Solution A is not realized by any unitary chiral algebra. Its 13 currents would generate the current
algebra of a reductive Lie algebra of dimension 13, whose levels are positive integers by unitarity. The
currents give 13 operators $\partial J^a$ and 91 operators $:\!J^aJ^b\!:$, minus the null states. Null states of
weight two occur only at level one, and their number is largest for $SO(5)_1\times SU(2)_1$, where it is $35+5=40$.
So there are always at least $13+91-40=64$ operators of weight two, but by \eqref{eq:vacAB} solution A has only 51.
Together with the results of section~\ref{sec:method}, this means that $K$ is the only unitary chiral algebra
with $c=32/5$ and the modular data $11^{35,581}_{32/5,\,1964.}$.

\section{Discussion}
\label{sec:discussion}

We have presented a general method to find all partition functions with given $S$, $T$ and $c$. The
primal approach gives approximate solutions and suggests which coefficients to scan. The dual approach
then scans the whole space of non-negative integers systematically, and its bounds can be made rigorous.

As far as we know there is no general method for step 3 of the reconstruction program. Our experience with $c=32/5$ is that, once the
partition function is known, associativity is a very strong condition: at low levels it determined the
OPE coefficients uniquely, for the field content suggested by the characters. We made extensive use of AI models in the search for $K$ and in the formal proof of its
properties, and we expect that many other RCFTs can be constructed
with their help. Whether all operator products can be determined systematically from the partition
function and associativity is the main open problem of the reconstruction program.

Our method uses only the crossing equation with a known finite matrix and the integrality of the
coefficients, so it can also be applied to other problems. We have tried it for non-unitary RCFTs and for
conformal defects of the Ising model. For Galois conjugates of the modular data of table~\ref{tab:results} we
find the characters of the known chiral algebra $W(2,9)$ at $c=-71$~\cite{Flohr}, and also solutions that are new
as far as we know, at $c=-17$, $-\tfrac{108}5$ and $-44$. We have not confirmed that they correspond to CFTs. For
defects the conformal weights are not known, and integrality can only be imposed on the number of operators in
an interval of conformal weights~\cite{FL}. Our results for the Ising model are consistent with the known
defects~\cite{OA}. We leave these directions to future work.

\section*{Acknowledgments}
I thank Xiao-Gang Wen for suggesting this problem and for taking part in the early stage of this
project, Kaiwen Sun for introducing me to the reconstruction program, and Sridip Pal, Leonardo Rastelli, Balt van Rees, Wenbin Yan, Shouzhuo Yang
and Xi Yin for helpful discussions. This work is supported by a start-up grant from Tsinghua
University. The integer scan algorithm was developed before AI models were used in this project, and was
presented at the conference \href{https://indico.global/event/16114/contributions/162833/}{Bootstrap 2026} in London in August 2026.
I used various frontier AI models in the calculations, the programs, the proof and its
formalization, and in preparing the text.

\paragraph{Note added.} Yu-tin Huang, Sungjay Lee and Yu-Ping Wang have obtained
related results. We have coordinated the submission of our papers, and I thank them for
this.

\appendix

\section{Derivative basis for the functionals}
\label{app:functional}

Here we compute the derivatives in \eqref{eq:alpha}. We write the characters in \eqref{eq:chihat} as
\begin{equation}
\hat\chi_{s_i+n}(\tau)=(-i\tau)^{1/4}\,e^{\,i\tau X_{i,n}},\qquad
X_{i,n}=2\pi\Bigl(s_i+n-\frac{c-1}{24}\Bigr).
\end{equation}
Their derivatives at $\tau=i$ are
\begin{equation}
(\tau\partial_\tau)^m\Bigl[(-i\tau)^{1/4}e^{\,i\tau X}\Bigr]_{\tau=i}=p_m(X)\,e^{-X},
\end{equation}
where the polynomials $p_m$ are given by $p_0=1$ and
\begin{equation}
p_{m+1}(X)=\bigl(\tfrac14-X\bigr)\,p_m(X)+X\,p_m'(X).
\end{equation}
For the values of $m$ in \eqref{eq:alpha} the two terms in \eqref{eq:F} contribute equally, so
\begin{equation}
\alpha(\hat F_{i,n})=2\,e^{-X_{i,n}}\sum_{a,m}\alpha_{a,m}\,\omega^{(a)}_i\,p_m(X_{i,n}).
\end{equation}
This is a positive exponential times a polynomial in the conformal weight. For the vacuum,
$\hat\chi_{\rm vac}=\hat\chi_0-\hat\chi_1$ gives the difference of two such terms.

\section{Numerical details}
\label{app:numerics}

This appendix gives the parameters of our computations that are not in the main text.

\paragraph{Primal approach.} The parameters are listed in table~\ref{tab:numerics}, where $n_{\max}$ is the
largest $n$ that we keep in \eqref{eq:expansion}. The precision must be high enough to resolve the squares of the
singular values, which are the eigenvalues of $M^{\mathsf T}M$. In all cases the gap in the singular values
exceeds 30 orders of magnitude.

\begin{table}[H]
\centering
\begin{tabular}{lccc}
\toprule
modular data & $n_{\max}$ & decimal digits & sampling points \\
\midrule
$c=32/5$ & 26, 40, 50 & 220, 460, 560 & 46, 82, 102 \\
$c=3$ and $c=4$ & 26, 34, 42 & 220, 400, 500 & 46, 70, 86 \\
all others & 26, 34, 42 & 300, 400, 500 & 60, 70, 86 \\
\bottomrule
\end{tabular}
\caption{Parameters of the primal approach. Each computation was done with three values of $n_{\max}$.}
\label{tab:numerics}
\end{table}

\paragraph{Dual approach.} For the scan of section~\ref{sec:scan} we use SDPB 2.4.0, modified to save a checkpoint during
the run for the hot start. At $\Lambda=20$ the functional has 116 components. The parameters of SDPB are
listed in table~\ref{tab:sdpb}; all others have their default values. The bounds on $d_1$ and $d_2$ at the
end of section~\ref{sec:compare} use the same parameters. The two rigorous bounds~\eqref{eq:xybounds} use a duality
gap of $0.005$.

\begin{table}[H]
\centering
\begin{tabular}{ll}
\toprule
parameter & value \\
\midrule
\texttt{precision} & 1000 (binary digits) \\
\texttt{dualityGapThreshold} & $10^{-17}$ \\
\texttt{primalErrorThreshold}, \texttt{dualErrorThreshold} & $10^{-30}$ \\
\texttt{initialMatrixScalePrimal}, \texttt{initialMatrixScaleDual} & $10^{60}$ \\
\texttt{feasibleCenteringParameter}, \texttt{infeasibleCenteringParameter} & $0.6$ \\
\texttt{maxComplementarity} & $10^{1000}$ \\
\texttt{maxIterations} & 1000 \\
\bottomrule
\end{tabular}
\caption{Parameters of SDPB.}
\label{tab:sdpb}
\end{table}

\section{Code and data}
\label{app:data}

Tables~\ref{tab:coefA} and~\ref{tab:coefB} list the first coefficients
$d^{(i)}_n$ of the two solutions at $c=32/5$.

The programs and data files are available at
\begin{center}
\url{https://github.com/suning-git/bootstrapping-2d-rcft}.
\end{center}
For each set of modular data, the files contain $S$, $s_i$ and $c$; the linear relations between the
coefficients; and the coefficients of all non-negative integer solutions, including those with a second
vacuum, up to the order to which they are reliable. The two functionals of section~\ref{sec:compare}
are also included.

\input{tables/coefficients}

\section{The coefficients of \texorpdfstring{$T_C$}{TC}}
\label{app:TC}

Let $J^a$ with $a=1,\ldots,8$ be the currents of $SU(3)_1$ in the basis $\lambda^a/2$ of Gell-Mann matrices, and
$A^j$, $B^j$, $D^j$ with $j=1,2,3$ the currents of the three copies of $SU(2)_1$ in the basis $\sigma^j/2$. Their OPEs are
\begin{equation}
J^a(z)J^b(w)\sim\frac{\delta^{ab}/2}{(z-w)^2}+\frac{if^{abc}J^c(w)}{z-w},\qquad
A^j(z)A^k(w)\sim\frac{\delta^{jk}/2}{(z-w)^2}+\frac{i\epsilon^{jkl}A^l(w)}{z-w},
\end{equation}
and the same for $B^j$ and $D^j$. The stress tensors are $T_{SU(3)}=\frac14\sum_aJ^aJ^a$ and $T_A=\frac13\sum_jA^jA^j$, and
similarly for $T_B$ and $T_D$. Here and below the products are normal ordered. The operator $T_C$ is
\begin{equation}
\begin{aligned}
T_C={}&\tfrac35\,T_{SU(3)}+\tfrac25\,(T_A+T_B+T_D)\\
&+\tfrac2{35}\sum_{j=1}^3m_j\bigl[A^jB^j+(J^j+A^j+B^j)D^j\bigr]-\tfrac2{35}\sum_{j=1}^3j^2J^j(A^j+B^j)\\
&+J^8\Bigl(\tfrac{16\sqrt7}{105}D^1-\tfrac{2\sqrt{35}}{21}D^2\Bigr)+\tfrac1{315}\sum_{j=1}^3j\,(A^j-B^j)\,v^j,
\end{aligned}
\end{equation}
where $(m_1,m_2,m_3)=(6,3,-2)$ and
\begin{equation}
\begin{aligned}
v^1&=8\sqrt6\,J^4+5\sqrt{30}\,J^5+9\sqrt{14}\,J^6,\\
v^2&=-5\sqrt{30}\,J^4+8\sqrt6\,J^5-9\sqrt{14}\,J^7,\\
v^3&=-9\sqrt{14}\,J^4+8\sqrt6\,J^6+5\sqrt{30}\,J^7.
\end{aligned}
\end{equation}
Equation~\eqref{eq:TCTC} uses the relations at level one: from the $JJ$ OPE alone, the coefficient of $(z-w)^{-2}$ is
$2T_C$ plus a combination of products of two currents that vanish at level one.

\end{document}

%% file: fig_program.tex
\begingroup
\definecolor{accent}{HTML}{257DE0}\definecolor{hotfill}{HTML}{E8F1FC}\definecolor{inkb}{HTML}{555555}%
\setlength{\unitlength}{1cm}\setlength{\fboxsep}{0pt}%
\newcommand{\stepbox}[4]{\put(#1,0){\makebox(0,0)[bl]{\fcolorbox{#2}{#3}{\parbox[c][1.05cm][c]{2.1cm}{\centering\footnotesize #4}}}}}%
\newcommand{\steparrow}[4]{%
  \put(#1,0){\color{#2}\put(0.10,0.52){\vector(1,0){1.10}}}%
  \put(#1,0){\put(0.65,0.68){\makebox(0,0)[b]{\footnotesize #3}}%
  \put(0.65,-0.22){\makebox(0,0)[t]{\color{inkb}\scriptsize\begin{tabular}[t]{@{}c@{}}#4\end{tabular}}}}}%
\begin{picture}(15.8,3.6)(0,-1.75)
\stepbox{0}{inkb}{white}{consistency\\conditions}
\stepbox{3.42}{inkb}{white}{modular data\\$(S,T)$}
\stepbox{6.84}{accent}{hotfill}{partition\\function $Z_i(\tau)$}
\stepbox{10.26}{inkb}{white}{chiral\\algebra}
\stepbox{13.68}{inkb}{white}{full CFT\\$\mathcal Z(\tau,\bar\tau)$}
\steparrow{2.12}{inkb}{step 1}{tabulated up to\\rank 12~\cite{NRW}}
\steparrow{5.54}{accent}{\textbf{step 2}}{exact: rank $\le4$~\cite{Rayhaun},\\two examples~\cite{EG,GM}\\this work: numerical,\\used at ranks 11 and 12}
\steparrow{8.96}{inkb}{step 3}{95 of 105 cases with\\rank $\le4$, $c\le24$~\cite{Rayhaun}\\Haagerup, $c=8$\\this work: $c=32/5$}
\steparrow{12.38}{inkb}{step 4}{enumerate the\\gluing matrix $M$}
\put(7.9,1.5){\makebox(0,0)[b]{\color{inkb}\footnotesize\itshape each step may have several answers, or none}}
\end{picture}
\endgroup

%% file: tables/coefficients.tex
\begin{table}[h]
\centering\small\renewcommand{\arraystretch}{1.25}
\begin{tabular}{rrrrrrrrr}
\toprule
$i$ & $s_i$ & $n=0$ & $n=1$ & $n=2$ & $n=3$ & $n=4$ & $n=5$ & $n=6$ \\
\midrule
1 & $0$ & 1 & 13 & 37 & 222 & 879 & 3376 & 11018 \\
2 & $\tfrac{2}{35}$ & 0 & 35 & 322 & 1911 & 8351 & 31388 & 103782 \\
3 & $\tfrac{22}{35}$ & 7 & 140 & 924 & 4557 & 18074 & 63021 & 197239 \\
4 & $\tfrac{32}{35}$ & 21 & 252 & 1491 & 6888 & 26117 & 88144 & 269262 \\
5 & $\tfrac{1}{5}$ & 1 & 69 & 561 & 3160 & 13454 & 49491 & 161419 \\
6 & $0$ & 0 & 36 & 451 & 2571 & 11667 & 43813 & 146419 \\
7 & $\tfrac{3}{7}$ & 7 & 147 & 1064 & 5474 & 22491 & 80178 & 255850 \\
8 & $\tfrac{5}{7}$ & 21 & 273 & 1743 & 8358 & 32753 & 112791 & 350791 \\
9 & $\tfrac{6}{7}$ & 35 & 357 & 2233 & 10227 & 39417 & 133294 & 409899 \\
10 & $\tfrac{3}{5}$ & 25 & 300 & 2025 & 9800 & 39375 & 136875 & 430700 \\
11 & $\tfrac{1}{5}$ & 2 & 116 & 1002 & 5513 & 23694 & 86880 & 283772 \\
\bottomrule
\end{tabular}
\caption{The coefficients $d^{(i)}_n$ of solution A, with 13 currents.}
\label{tab:coefA}
\end{table}

\begin{table}[h]
\centering\small\renewcommand{\arraystretch}{1.25}
\begin{tabular}{rrrrrrrrr}
\toprule
$i$ & $s_i$ & $n=0$ & $n=1$ & $n=2$ & $n=3$ & $n=4$ & $n=5$ & $n=6$ \\
\midrule
1 & $0$ & 1 & 28 & 131 & 678 & 2458 & 8336 & 24794 \\
2 & $\tfrac{2}{35}$ & 1 & 52 & 403 & 2275 & 9580 & 35204 & 114309 \\
3 & $\tfrac{22}{35}$ & 26 & 299 & 1703 & 7527 & 27704 & 90806 & 270959 \\
4 & $\tfrac{32}{35}$ & 1 & 78 & 702 & 3977 & 17056 & 62530 & 202839 \\
5 & $\tfrac{1}{5}$ & 2 & 105 & 781 & 4109 & 16709 & 59397 & 188555 \\
6 & $0$ & 0 & 51 & 545 & 3027 & 13246 & 48773 & 160195 \\
7 & $\tfrac{3}{7}$ & 1 & 78 & 703 & 4055 & 17731 & 66183 & 218140 \\
8 & $\tfrac{5}{7}$ & 27 & 351 & 2105 & 9777 & 37232 & 125788 & 384839 \\
9 & $\tfrac{6}{7}$ & 26 & 326 & 2054 & 9633 & 37505 & 127985 & 395889 \\
10 & $\tfrac{3}{5}$ & 25 & 300 & 2025 & 9800 & 39375 & 136875 & 430700 \\
11 & $\tfrac{1}{5}$ & 1 & 80 & 782 & 4564 & 20439 & 76974 & 256636 \\
\bottomrule
\end{tabular}
\caption{The coefficients $d^{(i)}_n$ of solution B, with 28 currents.}
\label{tab:coefB}
\end{table}